# Atomic-scale Josephson interference imaging for probing pairing symmetry in unconventional superconductors

Shiyuan Wang[1,#], Jiakang Zhang[1,#], Jingxiong Cheng[2,3,#], Feng Wu[4,5,#], Ziyuan Chen[1], Yixuan Wu[1,6], Yuanji Li[1,6], Jiashuo Gong[1,6], Yuguang Wang[1,6], Zengyi Du[6], Xiaoli Dong[4,7], Ziyi Liu[4,7,*], Da Wang[2,3,*], Qiang-Hua Wang[2,3,*], Dong-Lai Feng[6,8,*], Ya-Jun Yan[1,6,*]

[1]*Hefei National Research Center for Physical Sciences at the Microscale and School of Emerging Technology, University of Science and Technology of China, Hefei 230026, China*

[2]*National Laboratory of Solid State Microstructures and School of Physics, Nanjing University, Nanjing 210093, China*

[3]*Collaborative Innovation Center of Advanced Microstructures, Nanjing University, Nanjing 210093, China*

[4]*Beijing National Laboratory for Condensed Matter Physics and Institute of Physics, Chinese Academy of Sciences, Beijing 100190, China*

[5]*School of Physical Sciences, University of Chinese Academy of Sciences, Beijing 100190, China*

[6] *Hefei National Laboratory, Hefei 230088, China*

[7]*Key Laboratory of Advanced Optoelectronic Quantum Architecture and Measurement, Ministry of Education, School of Physics, Beijing Institute of Technology, Beijing 100081, China*

[8]*School of Physical Science and Technology, ShanghaiTech University, Shanghai 201210, China*

[#]***Those authors contributed equally to this work.***

*Corresponding authors: Ziyi Liu, zy_liu@iphy.ac.cn;

Da Wang, dawang@nju.edu.cn;

Qianghua Wang, qhwang@nju.edu.cn;

Dong-Lai Feng, dlfeng@shanghaitech.edu.cn;

Ya-Jun Yan, yanyj87@ustc.edu.cn.

## Abstract

**The symmetry and phase structure of the superconducting order parameter are central to understanding unconventional superconductivity, yet distinguishing competing pairing states remains challenging because conventional quasiparticle spectroscopy primarily probes the magnitude and momentum dependence of the superconducting gap. Here, we establish atomic-scale scanning Josephson tunneling microscopy (SJTM) using stable Pb-functionalized superconducting tips to investigate Cooper-pair tunneling in $Bi_2Sr_2CaCu_2O_{8+\delta}$ (Bi2212), $Li_{0.84}Fe_{0.16}OHFeSe$,**

**and bulk FeSe. Remarkably, these systems exhibit distinct intra-unit-cell Josephson interference patterns. In Bi2212, the Josephson response is pronounced at the planar O sites but vanishes at the Cu sites and along the Cu-Cu plaquette diagonals. In $Li_{0.84}Fe_{0.16}OHFeSe$, pronounced Josephson maxima emerge near the midpoints of nearest-neighbor Fe–Fe bonds, and it is strongly suppressed at all the atomic sites and along the Fe–Fe plaquette diagonals. In contrast, bulk FeSe exhibits a spatially modulated but finite Josephson response throughout the unit cell. Combined with symmetry analysis and theoretical calculations, these observations establish a connection between symmetry-enforced Josephson nodal structures and the underlying pairing symmetry, supporting predominantly $d_{x^2-y^2}$-wave pairing in Bi2212 and nodeless *d*-wave pairing in $Li_{0.84}Fe_{0.16}OHFeSe$, while remaining consistent with an $A_{1g}$ pairing state in bulk FeSe without uniquely identifying its specific form. Our results establish atomic-scale Josephson interference as a powerful phase-sensitive approach for constraining competing pairing states in unconventional superconductors.**

# I. INTRODUCTION

Superconducting order parameter symmetry is a fundamental issue in understanding the physics and microscopic mechanism of superconductivity. Beyond describing Cooper-pair formation, the order parameter encodes the momentum-space symmetry and internal phase structure of the superconducting state. In unconventional superconductors, the pairing order parameter can exhibit sign changes across different momentum directions or distinct Fermi-surface pockets, as exemplified by the $d_{x^2-y^2}$-wave pairing in cuprates and the widely discussed $s_{\pm}$-wave pairing in iron-based superconductors [1–5]. The magnitude and momentum dependence of the superconducting gap can be investigated using various experimental techniques, including angle-resolved photoemission spectroscopy (ARPES) [6–8], quasiparticle tunneling spectroscopy and quasiparticle interference (QPI) in scanning tunneling microscopy (STM) [9–11]. However, distinct pairing states can exhibit similar gap magnitudes and momentum-space distributions while possessing fundamentally different phase structures. Consequently, conventional quasiparticle spectroscopy alone may not be sufficient to distinguish competing pairing states [12]. Developing experimental approaches capable of directly probing the phase structure of Cooper pairs is therefore essential for identifying the pairing symmetry of unconventional superconductors.

The Josephson effect provides a unique opportunity to probe superconducting pairing phases because it directly involves the coherent tunneling of Cooper pairs. Early Josephson junction experiments provided crucial evidence for $d_{x^2-y^2}$-wave pairing in cuprate superconductors [13–16]. However, conventional phase-sensitive Josephson measurements often rely on carefully engineered junction geometries and well-controlled interfaces, with their implementation and interpretation potentially complicated by interfacial disorder, microscopic structural inhomogeneity, and crystallographic misalignment [1,13,16,17]. Scanning Josephson tunneling microscopy (SJTM), which employs a superconducting tip to form a local Josephson junction with the superconducting sample, combines the phase sensitivity of the Josephson effect with the atomic-scale spatial resolution of STM. Notably, Choubey and Hirschfeld theoretically demonstrated that coherent interference among spatially extended tunneling channels can encode the phase structure of the superconducting order parameter into the spatial distribution of the Josephson response [18]. For an $s$-wave tip on a $d_{x^2-y^2}$-wave $Bi_2Sr_2CaCu_2O_{8+\delta}$ (Bi2212) sample, the Josephson tunneling amplitudes associated with two orthogonal directions have opposite signs, reflecting the sign reversal of the $d_{x^2-y^2}$-wave order parameter under a 90° rotation. Although STM measures the magnitude of the Josephson response rather than its sign, the underlying phase interference manifests itself as a pronounced intra-unit-cell spatial modulation, with maxima near the O sites and complete cancellation at the Cu sites and along the Cu–Cu diagonal directions [18]. This theoretical prediction highlights the potential of SJTM for probing unconventional pairing symmetry, although its characteristic atomic-scale spatial structure remained to be experimentally verified.

In addition to cuprates, iron-based superconductors provide an important platform for investigating distinct superconducting phase structures. Most iron-based superconductors possess both hole pockets around $\Gamma$ point and electron pockets around M points, their pairing state is commonly associated with $s_{\pm}$ symmetry, characterized by opposite signs of the order parameter on hole and electron pockets [2,3,19]. However, heavily electron-doped FeSe-based superconductors exhibit a markedly different Fermi-surface topology, with only electron pockets around M points [20–22], giving rise to considerable debate over their pairing symmetry. Several competing pairing states have been proposed, including sign-preserving $s_{++}$, extended $s_{\pm}$, and nodeless $d$-wave pairing [23–32]. Since these candidate states can all produce a fully-developed superconducting gap, they are difficult to distinguish using conventional tunneling spectroscopy alone. Although impurity-scattering and quasiparticle-interference studies have provided insights into their pairing sign structure [11,27,28,32,33], the debate remains unresolved, motivating the application of phase-sensitive probes, such as SJTM, to directly investigate the phase structure of the superconducting order parameter and distinguish competing pairing states.

Here, we employ a stable and reliable Pb-functionalized superconducting tip to investigate the atomic-scale Josephson response of several unconventional superconductors. We first investigate Bi2212 and observe a pronounced Josephson response centered near the planar O sites of the $CuO_2$ plane, accompanied by strong suppression at the Cu sites and along the Cu–Cu plaquette diagonals. This spatial pattern is in good agreement with the theoretically predicted interference features associated with $d_{x^2-y^2}$-wave pairing, demonstrating the capability of SJTM to resolve pairing-symmetry-dependent spatial structures. We then extend our measurements to bulk FeSe and heavily electron-doped $Li_{0.84}Fe_{0.16}OHFeSe$ superconductors. In contrast to the relatively extended Josephson response observed in bulk FeSe, $Li_{0.84}Fe_{0.16}OHFeSe$ exhibits a highly selective intra-unit-cell Josephson pattern, with the signal predominantly concentrated at the hollow sites between neighboring Fe–Fe bonds and separated by pronounced Josephson nodal lines. Combined with site-dependent tunneling spectroscopy and microscopic theoretical analysis, our results show that this spatial pattern is most consistent with a nodeless $d$-wave pairing state characterized by sign changes under specific mirror symmetries. These findings demonstrate that intra-unit-cell Josephson interference can reveal the internal phase structure of superconducting states through symmetry-dependent coherent cancellation, providing an atomic-scale phase-sensitive approach to investigating pairing symmetry in unconventional superconductors.

## II. METHODS

Bi2212, $Li_{0.84}Fe_{0.16}OHFeSe$, and FeSe single crystals were mechanically cleaved at 80 K in ultrahigh vacuum with a base pressure below $2 \times 10^{-10}$ mbar and immediately transferred into a UNISOKU-1300 STM. Clean Pb (111) surfaces were prepared by repeated sputtering and annealing cycles. Pb-coated superconducting tips were prepared by deeply indenting NbTi tips into a clean Pb (111) surface, thereby transferring Pb clusters onto the tip apex. The tips were further conditioned on the Pb (111) surface until both atomically resolved topographic images and well-defined superconducting gap features were obtained, ensuring their suitability for subsequent SJTM measurements. The $\mathrm{d}I/\mathrm{d}V$ spectra were collected by a standard lock-in technique with a modulation frequency of 731 Hz and a modulation amplitude $\Delta V$ = 10-30 μV. All measurements presented in the main text were performed at temperatures of approximately 0.4 K or 2 K.

## III. EXPERIMENTAL RESULTS

### A. Conventional $s$-wave benchmark for atomic-scale Josephson imaging

Figure 1(a) schematically illustrates our SJTM setup, in which a conventional $s$-wave superconducting tip is used to probe the local Josephson response of superconducting samples with different pairing symmetries. The superconducting tip and sample form a weakly coupled superconductor–insulator–superconductor (SIS) junction, allowing Cooper-pair tunneling to be investigated with atomic-scale spatial resolution. We first characterized the Pb-coated NbTi tip on a clean Pb (111) surface, with its atomically resolved topographic image shown in Fig. 1(b). Pb is a well-established conventional $s$-wave superconductor with two superconducting gaps associated with different electronic bands [34,35]. A representative tunneling spectrum of the Pb-vacuum-Pb junction is shown in Fig. 1(c), exhibiting two pairs of sharp coherence peaks at $|eV| \simeq \Delta_{s,i} + \Delta_t$, where $\Delta_{s,i}$ and $\Delta_t$ denote the superconducting gaps of the two electronic bands of the Pb sample and the tip, respectively.

At low bias, the SIS junction exhibits clear signatures of Josephson tunneling. As shown in Figs. 1(d) and 1(e), the measured *I–V* curve displays a pronounced current maximum at positive bias and a corresponding minimum at negative bias, while the differential conductance spectrum shows a sharp zero-bias peak accompanied by negative differential conductance on both sides. These features are characteristic of Josephson tunneling in the thermally fluctuation-dominated phase-diffusion regime, where the low-bias Josephson current can be described by the Ivanchenko–Zil'berman (IZ) model [36-38]:

$$I_{\mathrm{J}}(V) = \frac{I_c^2 Z_{\mathrm{env}}}{2} \frac{V}{V^2 + V_p^2} \qquad (1)$$

where $I_c$ is the Josephson critical current of the junction, $Z_{\mathrm{env}}$ is the effective dissipative impedance, and $V_p$ is the characteristic voltage associated with phase diffusion. As shown by the red curve in Fig. 1(d), the IZ model reproduces the experimental *I–V* characteristics well, confirming that the observed low-bias response is consistent with phase-diffusive Josephson tunneling.

According to the IZ model, the current extrema occur at $\pm V_p$. We define $I_{\mathrm{max}}$ as half the difference between the positive and negative current extrema [Fig. 1(d)], while $G_0$ denotes the height of the zero-bias Josephson conductance peak [Fig.1(e)]. These quantities are related to $I_c$ through

$$I_{\mathrm{max}} = \frac{I_c^2 Z_{\mathrm{env}}}{4V_p}, \quad G_0 = \frac{I_c^2 Z_{\mathrm{env}}}{2V_p^2} = \frac{2I_{\mathrm{max}}}{V_p} \qquad (2)$$

For a given tip and experimental configuration, $Z_{\mathrm{env}}$ and $V_p$ can generally be treated as approximately constant. Consequently, both $I_{\mathrm{max}}$ and $G_0$ scale with $I_c^2$, thus serve as convenient measures of the relative Josephson response. Importantly, SJTM measures the relative magnitude of $I_c$ rather than its sign, and therefore does not directly resolve the phase sign of the local Josephson coupling.

Finally, to establish a spatial reference for conventional *s*-wave Josephson tunneling, we mapped $G_0$ over the atomically resolved Pb (111) surface. As shown in Fig. 1(f), the Josephson signal remains finite throughout the field of view (FOV), without discernible lattice-periodic modulation. This relatively uniform Josephson response provides a reference for the unconventional superconductors investigated below, where coherent interference among spatially extended tunneling channels can lead to strong intra-unit-cell modulation and symmetry-dependent cancellation of the Josephson signal.

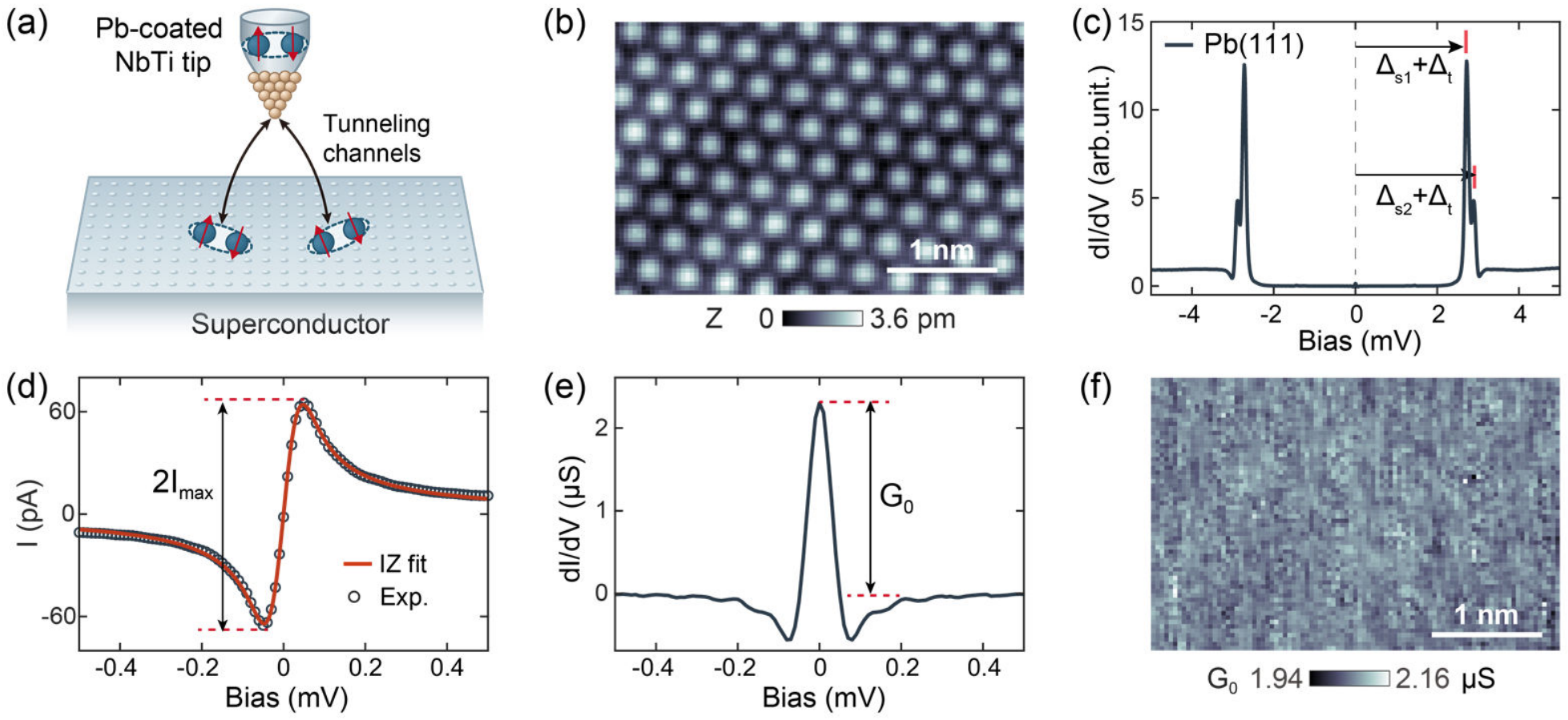

**FIG. 1. Characterization of atomic-scale Josephson tunneling in a Pb–vacuum-Pb junction.** (a) Schematic illustration of SJTM, in which a Pb-coated NbTi superconducting tip probes the local Josephson response of a superconducting sample. (b) Atomically resolved topographic image of the Pb (111) surface. (c) Representative differential conductance spectrum of the Pb-vacuum-Pb junction, showing two pairs of superconducting coherence peaks at $|eV| \simeq \Delta_{s,i} + \Delta_t$, where $\Delta_{s,i}$ and $\Delta_t$ are the superconducting gaps of the two bands of Pb and the tip, respectively. (d) Low-bias $I$–$V$ curve of the Pb-vacuum-Pb junction (open circles), together with a fit to the IZ model (red curve). $I_{\text{max}}$ denotes half the difference between the positive and negative current extrema. (e) Corresponding differential conductance spectrum, exhibiting a sharp zero-bias Josephson peak accompanied by negative differential conductance on both sides. $G_0$ denotes the height of the zero-bias peak. (f) Spatial map of $G_0$ acquired in the same FOV of panel (b), showing a finite Josephson response without discernible lattice-periodic modulation. Measurement conditions: (b) $V_{\text{b}} = 5$ mV, $I_{\text{t}} = 25$ nA, $T = 0.4$ K; (c) $V_{\text{b}} = 5$ mV, $I_{\text{t}} = 5$ nA, $\Delta V = 10$ μV, $T = 0.4$ K; (d),(e) $V_{\text{b}} = 5$ mV, $I_{\text{t}} = 25$ nA, $\Delta V = 10$ μV, $T = 0.4$ K; (f) $V_{\text{b}} = 5$ mV, $I_{\text{t}} = 25$ nA, $\Delta V = 30$ μV, $T = 0.4$ K.

## B. Pairing symmetry-enforced Josephson cancellation in Bi2212

Having established the Josephson tunneling characteristics using a Pb-vacuum-Pb junction, we next use this Pb-coated NbTi tip to probe Bi2212 ($T_{\text{c}} \sim 91.7$ K, Fig. S1 of SM), a well-established $d_{x^2-y^2}$-wave superconductor, to investigate the atomic-scale spatial structure of its Josephson response. Figure 2(a) shows an atomically resolved topographic image of the BiO surface, with the underlying $CuO_2$ lattice overlaid for comparison. Although the cleaved surface is terminated by the BiO layer, the BiO and underlying SrO layers are generally considered insulating, allowing STM measurements to probe the electronic states of the underlying $CuO_2$ plane [10,39-41]. The Cu atoms in the $CuO_2$ plane are located directly beneath the Bi atoms in the BiO layer, while the planar O atoms lie between neighboring Cu atoms. This atomic registry allows us to identify the Cu and O sites for spatially resolved Josephson measurements.

Figure 2(b) displays the spatial map of $I_{\mathrm{max}}$, revealing a pronounced intra-unit-cell modulation of the Josephson response. The Josephson signal is predominantly concentrated around the planar O sites and is strongly suppressed at the Cu sites and along the Cu–Cu plaquette diagonals. The spatial distribution is therefore characterized by O-site-centered Josephson maxima separated by pronounced nodal regions. Additional maps acquired over multiple regions show consistent results, please see Fig. S2 of SM.

We compare the tunneling spectra acquired at a Cu site and its four nearest-neighbor O sites, as numbered in Fig. 2(a). As shown in Fig. 2(c), these spectra exhibit nearly identical line profile with a pair of obvious coherence peak at ~ ±28 meV, corresponding to $\pm (\Delta_s + \Delta_t)$, indicating that the quasiparticle gap remains essentially unchanged across these atomic sites. In contrast, their low-bias Josephson responses differ dramatically. As shown in Fig. 2(d), pronounced current extrema indicating the existence of Josephson response are observed at all four O sites, whereas no discernible signal is detected at the central Cu site. This site-dependent Josephson response is further demonstrated by the spatially resolved spectra shown in Fig. 2(e), acquired along the two cuts indicated in Fig. 2(a). Along cut #1, which crosses neighboring O sites along the O–O direction, the spectrum exhibits pronounced current extrema at the O sites, which are strongly suppressed between them. By comparison, the current extrema remain undetectable along cut #2, which crosses Cu sites along the Cu–Cu plaquette diagonal. The Josephson response results are the same under different tunneling barriers, as shown in Fig. S2 of SM. Therefore, the suppression of the Josephson response at the Cu site occurs despite a nearly unchanged quasiparticle gap and reflects the spatial structure of the Cooper-pair tunneling response.

Beyond this site-selective modulation, the Josephson signal around each O site exhibits a pronounced anisotropic fine structure. As illustrated by the spatial line profiles of normalized $I_{\mathrm{max}}$ in Fig. 2(f), extracted along cuts #3 and #4 indicated in Fig. 2(b), the spatial distribution of $I_{\mathrm{max}}$ around the O site is narrower along the Cu–Cu bond direction and more extended along the perpendicular direction. The corresponding profiles can be fitted by Gaussian functions, yielding different full widths at half maximum (FWHMs) along the two directions. The resulting angular dependence of the FWHM can be described by an ellipse with an anisotropy ratio of ~1.35 [Fig. 2(g)], with its short axis oriented along the Cu–Cu bond direction.

Remarkably, our experimental observations are in excellent qualitative agreement with the theoretical predictions based on a continuum-space formulation of Josephson tunneling between an $s$-wave superconducting tip and a $d$-wave cuprate [18]. This agreement further supports the close connection between the spatial structure of the Josephson response and the underlying $d_{x^2-y^2}$-wave pairing symmetry. While the overall spatial distribution is well captured by the theoretical predictions, some differences remain in the fine spatial pattern around individual O sites, particularly in the detailed anisotropic profile, which will be discussed later.

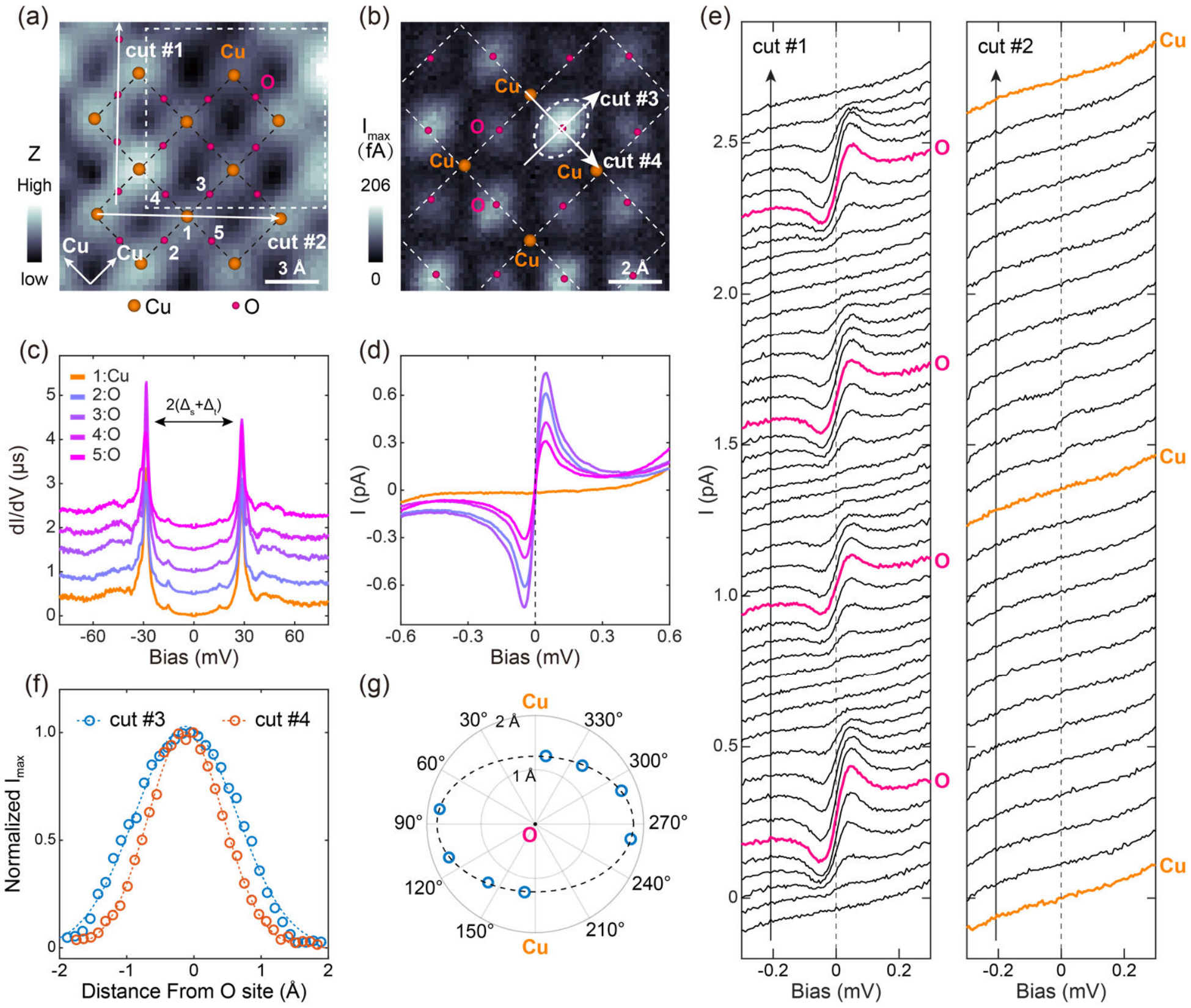

**FIG. 2. Atomic-scale Josephson interference in Bi2212.** (a) Atomically resolved topographic image of the BiO surface with the underlying $CuO_2$ lattice overlaid. Orange and magenta dots denote the Cu and planar O sites, respectively. (b) Spatial map of the Josephson current amplitude $I_{\text{max}}$, acquired at $T = 0.4$ K over the region indicated by the white dashed box in panel (a). (c) Representative tunneling spectra acquired at 0.4 K for the numbered atomic sites in panel (a), showing nearly identical superconducting gap features. (d) Corresponding low-bias $I$–$V$ curves, revealing pronounced Josephson signals at the O sites but no discernible signal at the Cu site. (e) Spatially resolved $I$–$V$ curves acquired at $T = 2$ K along cuts #1 and #2 indicated in panel (a), with the O and Cu sites labeled in magenta and orange, respectively. (f) Spatial line profiles of the normalized $I_{\text{max}}$ around an O site, extracted along cuts #3 and #4 indicated in panel (b), together with Gaussian fits, revealing the anisotropic spatial distribution of the Josephson response. (g) Angular-dependent FWHM of the spatial line profiles of the normalized $I_{\text{max}}$ around an O site, showing an elliptical spatial profile with its short axis oriented along the Cu–Cu bond direction. Measurement conditions: (a) $V_{\text{b}} = 10$ mV, $I_{\text{t}} = 400$ pA, $T = 0.4$ K; (b-d) $V_{\text{b}} = 10$ mV, $I_{\text{t}} = 400$ pA, $\Delta V = 30$ μV, $T = 0.4$ K; (e) cut #1: $V_{\text{b}} = 10$ mV, $I_{\text{t}} = 400$ pA, $\Delta V = 30$ μV, $T = 2$ K; cut #2: $V_{\text{b}} = 6$ mV, $I_{\text{t}} = 500$ pA, $\Delta V = 30$ μV, $T = 2$ K.

## C. Atomic-scale Josephson cancellation in electron-doped $Li_{0.84}Fe_{0.16}OHFeSe$

We next apply the same SJTM technique to the heavily electron-doped iron-based superconductor $Li_{0.84}Fe_{0.16}OHFeSe$ with $T_c$ ~ 41 K (Fig. S3 of SM). Figure 3(a) shows a representative atomically resolved topographic image of the exposed Se-terminated surface of $Li_{0.84}Fe_{0.16}OHFeSe$ after cleavage. The upper Se atoms (Se up), lower Se atoms (Se down), and Fe atoms are marked by magenta, cyan, and orange dots, respectively. The atomic lattice provides a reference for identifying the different atomic and interstitial positions in the Josephson measurements. Figure 3(b) presents the spatial map of the zero-bias conductance $G_0$, which characterizes the local Josephson response. Strikingly, the Josephson response exhibits a highly nonuniform spatial distribution, with pronounced signals predominantly concentrated around the midpoints of nearest-neighbor Fe–Fe bonds, while remaining strongly suppressed at both Fe and Se atomic sites and along the Fe–Fe plaquette diagonals. Moreover, the localized Josephson features around the Fe–Fe bond centers are also not circular but exhibit a noticeable anisotropy in their spatial profiles.

To examine the site dependence of the Josephson response, we compare the tunneling spectra acquired at different atomic and interstitial sites. As shown in Fig. 3(c), all spectra exhibit similar overall line shapes, featuring two pairs of pronounced superconducting coherence peaks located at approximately 9 and 16 meV. In contrast, the corresponding low-bias *I–V* curves reveal a striking contrast [Fig. 3(d)]: a pronounced Josephson response is observed at the interstitial hollow site between neighboring Fe atoms, whereas the signals at all four atomic sites remain essentially undetectable. The spatial modulation of Josephson response is further resolved by the spatially resolved spectra shown in Fig. 3(e). Along cut #1, pronounced zero-bias Josephson features emerge as the tip passes through the interstitial hollow sites between neighboring Fe atoms and are strongly suppressed at the intervening positions. In contrast, along cut #2, which follows a Josephson nodal direction, the Josephson response remains undetectable throughout the measured trajectory. The same characteristic spatial patterns are consistently reproduced in measurements over multiple regions and under different tunneling barrier conditions (Fig. S3 of SM), confirming the robustness of the pronounced intra-unit-cell modulation and nodal structure of the Josephson response in $Li_{0.84}Fe_{0.16}OHFeSe$.

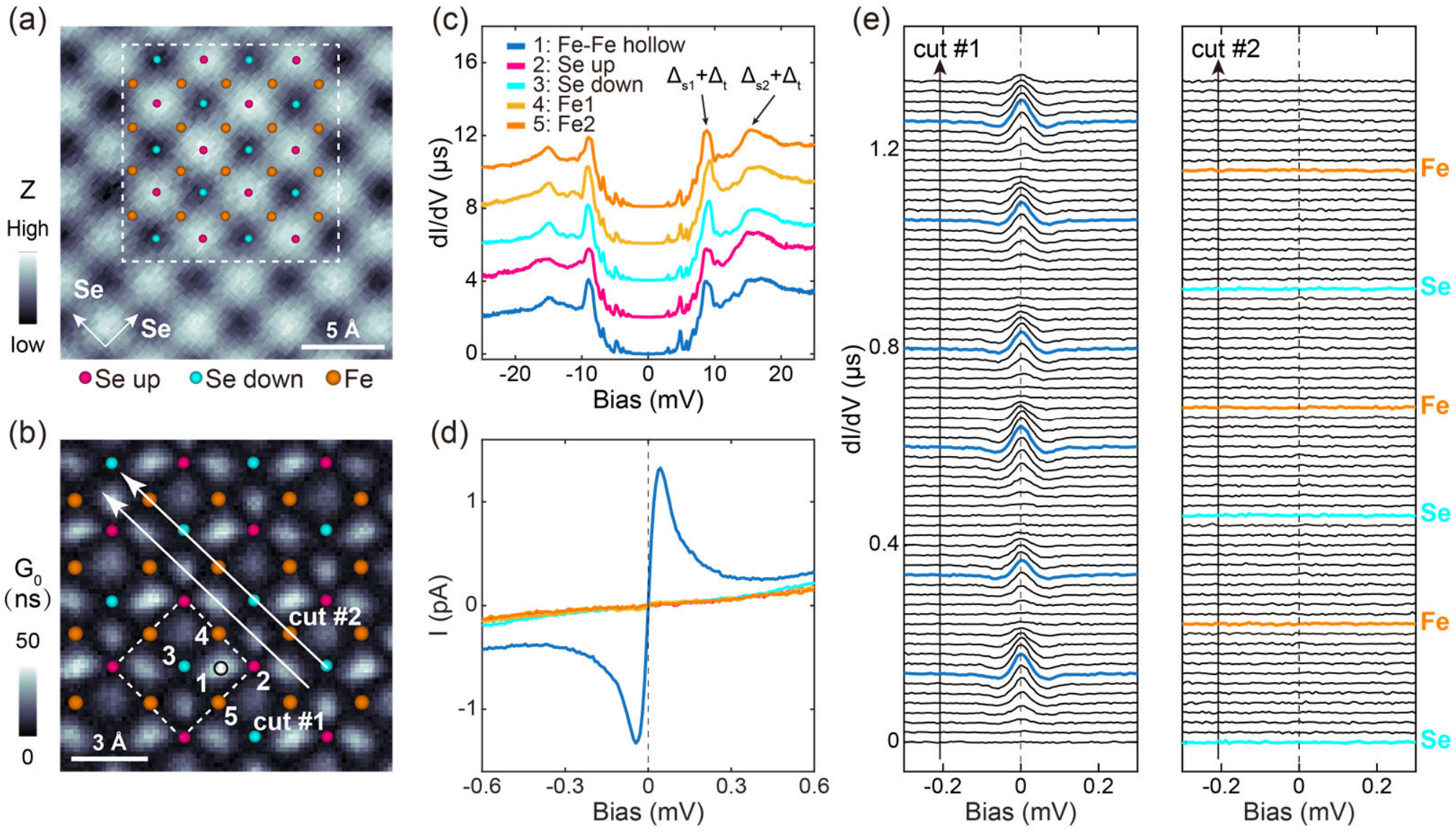

**FIG. 3. Site-selective atomic-scale Josephson response in $Li_{0.84}Fe_{0.16}OHFeSe$.** (a) Atomically resolved topographic image of the exposed Se-terminated surface after cleavage. The upper Se atoms (Se up), lower Se atoms (Se down), and Fe atoms are marked by magenta, cyan, and orange dots, respectively. (b) Spatial map of the zero-bias conductance $G_0$ over the region indicated by the white dashed box in panel (a). (c) Representative tunneling spectra acquired at the hollow site between Fe-Fe bond (point 1), the Se-up (point 2) and Se-down (point 3) sites, and two Fe sites (points 4 and 5), as numbered in panel (b), with the gap features at $\Delta_{s1} + \Delta_t$ and $\Delta_{s2} + \Delta_t$ indicated. (d) Corresponding low-bias $I$–$V$ curves, revealing a pronounced Josephson response at the hollow site while the signals at the Se and Fe sites remain essentially undetectable. (e) Spatially resolved tunneling spectra along cuts #1 and #2 indicated in panel (b), with the hollow, Fe and Se sites labeled in blue, orange and magenta, respectively. Measurement conditions: (a) $V_b$ = 100 mV, $I_t$ = 10 pA, $T$ = 0.4 K; (b)–(e) $V_b$ = -10 mV, $I_t$ = 10 nA, $\Delta V$ = 30 μV, $T$ = 0.4 K.

## D. Spatially modulated Josephson response with nonzero minima in bulk FeSe

For comparison, we further investigate bulk FeSe, another member of the FeSe-based superconducting family. Although bulk FeSe shares the same FeSe superconducting layer structure with $Li_{0.84}Fe_{0.16}OHFeSe$, the two systems exhibit distinct Fermi-surface topologies [22,42–44]. Unlike heavily electron-doped $Li_{0.84}Fe_{0.16}OHFeSe$, bulk FeSe retains both hole pockets around the Γ point and electron pockets around the M points, and is commonly discussed in the context of $s_{\pm}$-wave pairing [45–47]. This provides an opportunity to compare the atomic-scale Josephson responses of FeSe-based superconductors with different electronic structures and candidate pairing symmetries.

Figure 4(a) shows an atomically resolved topographic image of the FeSe surface, with the atomic sites marked out by the same color-coded dots as in Fig. 3(a). The corresponding spatial map of the Josephson response, represented by $I_{max}$, is displayed in Fig. 4(b). In contrast to the highly site-selective Josephson response in $Li_{0.84}Fe_{0.16}OHFeSe$, a finite Josephson signal is observed at all measured atomic and interstitial sites in bulk FeSe, although its intensity varies substantially across the unit cell, with the strongest response appearing near the Se-up sites.

To further examine the site dependence of the Josephson response, we compare the tunneling spectra acquired at different atomic sites. As shown in Fig. 4(c), all spectra exhibit multiple pairs of superconducting coherence peaks at approximately the same energies across the different atomic sites. While the peak positions remain essentially unchanged, their intensities show pronounced spatial variations. The corresponding low-bias $I–V$ curves [Fig. 4(d)] reveal a finite Josephson response at all four atomic sites, with a substantially stronger signal at the Se-up site. This behavior is further confirmed by the spatially resolved $I–V$ spectra shown in Fig. 4(e), acquired along the two cuts indicated in Fig. 4(a), where a finite Josephson response persists throughout both trajectories, including at the different atomic and interstitial sites.

These results reveal a spatially modulated Josephson response with finite minima in bulk FeSe, in marked contrast to the pronounced suppression and disappearance of the Josephson signal along specific directions in $Li_{0.84}Fe_{0.16}OHFeSe$. The distinct intra-unit-cell Josephson patterns in these two FeSe-based superconductors highlight the sensitivity of atomic-scale Cooper-pair tunneling to the underlying superconducting pairing states.

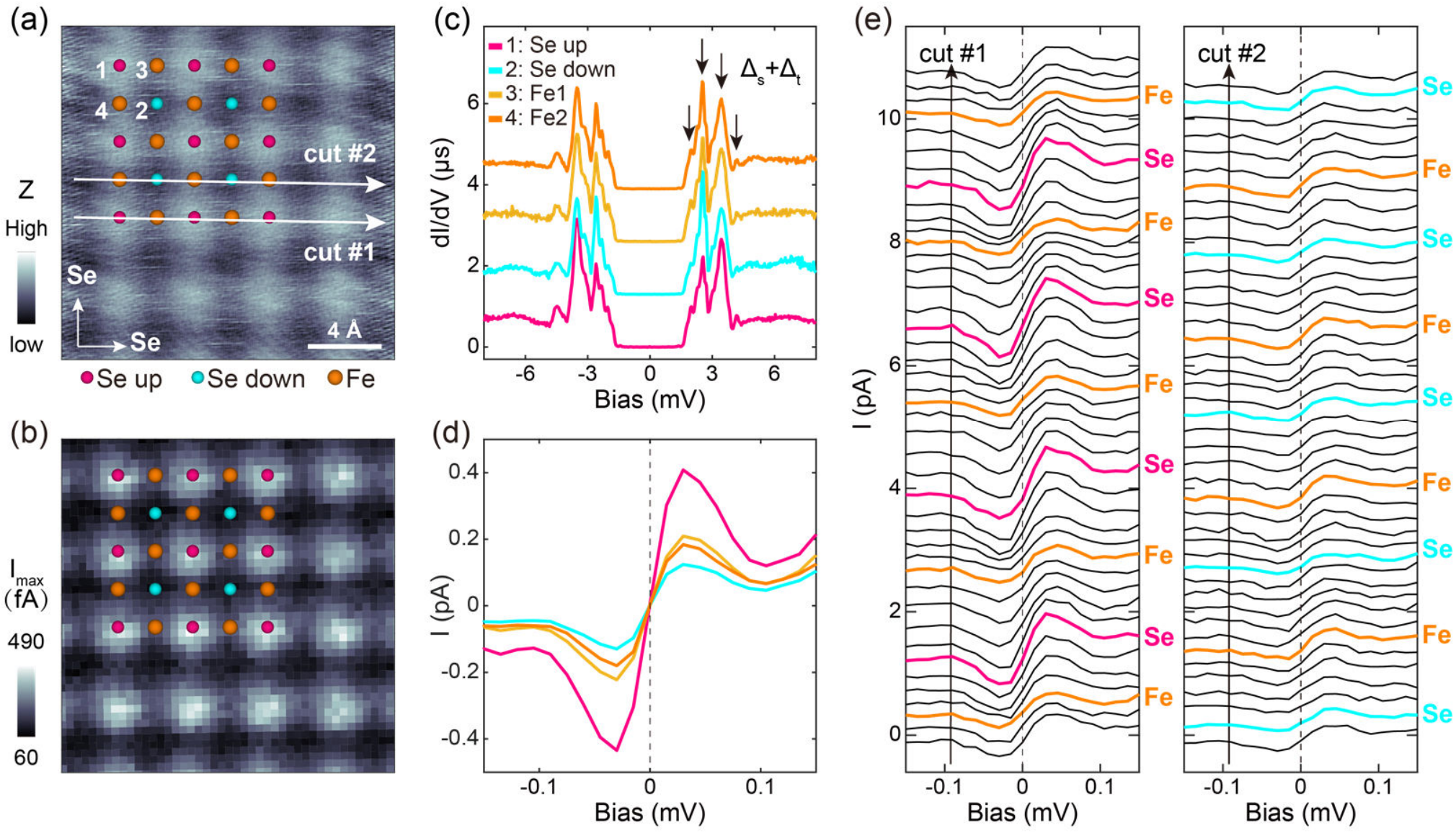

**FIG. 4. Spatially extended Josephson response in bulk FeSe.** (a) Atomically resolved topographic image of the FeSe surface, with the atomic sites marked out by the color-coded dots. (b) Spatial map of $I_{max}$ over the same region as panel (a), with the atomic positions overlaid. (c) Representative tunneling spectra acquired at the four numbered sites (1: Se up, 2: Se down, 3: Fe1, 4: Fe2) as indicated in panel

(a), showing multiple pairs of superconducting coherence peaks (black arrows). (d) Corresponding low-bias *I–V* curves, revealing finite Josephson responses at all four sites, with the strongest response at the Se-up site. (e) Spatially resolved *I–V* curves along cuts #1 and #2 indicated in panel (a), with the Fe and Se sites labeled in orange and magenta/cyan, respectively, confirming a finite Josephson response throughout both trajectories. Measurement conditions: (a) $V_b = 80$ mV, $I_t = 100$ pA, $T = 0.4$ K; (b)–(e) $V_b = 8$ mV, $I_t = 6$ nA, $\Delta V = 30$ μV, $T = 0.4$ K.

## IV. THEORETICAL ANALYSIS

To further understand the origin of the distinct intra-unit-cell Josephson patterns observed in these three superconducting systems, we performed a symmetry analysis and theoretical calculations of the space-dependent Josephson critical current $I_c(\vec{r})$ as given by (see part 4 of SM for derivation)

$$I_c(\vec{r}) = \lambda T \sum_{i\omega_n;ij;ab} w_{ia}(\vec{r}) w_{jb}(\vec{r}) \frac{F_{ia;jb}(\omega_n)}{\sqrt{\omega_n^2 + \Delta_{tip}^2}}$$

where $\lambda = \frac{2e}{\hbar} \pi N_{tip} \Delta_{tip} t^2$ with $N_{tip}$ and $\Delta_{tip}$ the density of states of the normal state and gap of the tip, respectively, and $t$ the tunneling matrix element. $w_{ia}(\vec{r})$ is the Wannier function of orbital-$a$ located at lattice site-$i$, and $F_{ia;jb}(\omega_n)$ is the anomalous Green’s function with Matsubara frequency $i\omega_n$. Here, we have assumed spin-singlet pairing in both the tip and the sample, since the tip used in SJTM is a conventional superconductor (Pb or NbTi). (If the sample is instead spin-triplet, the first order contribution to the Josephson current vanishes, and we have to go beyond the first order approximation to obtain a second harmonic Josephson current, which is expected to be quite small.) It can be proved that $I_c(\vec{r})$ carries the same irreducible representation $\Gamma$ as the anomalous Green’s function and thus as the pairing Hamiltonian, i.e.

$$I_c(g^{-1}r) = \chi_g^{\Gamma} I_c(r)$$

where $\chi_g^{\Gamma}$ is the character of the symmetry operation $g$ in the $\Gamma$-representation. This relation leads to a criterion: **if there exists a symmetry operation $\boldsymbol{g}$ with character $\boldsymbol{\chi_g^{\Gamma} = -1}$, then $\boldsymbol{I_c(\vec{r}) = 0}$ at positions $\boldsymbol{\vec{r} = g\vec{r}}$.** This criterion allows us to determine the nodal structure of $I_c(\vec{r})$. It applies to both single-orbital and multi-orbital systems, and can be generalized to superconducting pairings belonging to higher $n_{\Gamma}$-dimensional representations as long as $\chi_g^{\Gamma} = -n_{\Gamma}$.

Based on this symmetry principle, let us consider the $D_{4h}$ point group which is relevant to both cuprates and pnictides. For $B_{1g}$-pairing ($d_{x^2-y^2}$-wave), there are four sets of symmetry operations with character $-1$: $2C_4, 2C_2'', 2S_4, 2\sigma_d$. Any one of these symmetries leads to the nodal lines of $I_c(r)$ along (1,1) and (1,-1) directions, as observed in both Bi2212 and $Li_{0.84}Fe_{0.16}OHFeSe$. This symmetry protected nodal structure is quite robust unless these four symmetries are all broken. For $B_{2g}$-pairing ($d_{xy}$-wave), there are also four sets of symmetries with character $-1$: $2C_4, 2C_2', 2S_4, 2\sigma_v$, any one of which protects nodal lines of $I_c(\vec{r})$ along $(1,0)$ and $(0,1)$ directions. By contrast, for $A_{1g}$-pairing, although the pairing function may be unconventional with sign change, there are no symmetry protected nodes in $I_c(\vec{r})$, since all the symmetry characters are +1. This is observed in bulk FeSe, and may also be the case in bilayer nickelates with $s_{\pm}$-wave pairing [48-51].

To further support the above symmetry analysis, we have performed numerical calculations of $I_c(\vec{r})$ for the three materials: Bi2212, $Li_{0.84}Fe_{0.16}OHFeSe$, and bulk FeSe (see part 4 of SM for model and calculation details). Figure 5 summarizes the momentum-space phase structures of the superconducting gap functions (top row) and their corresponding real-space Josephson interference patterns (bottom row). For Bi2212, we considered three candidate pairing states: $B_{1g}$ ($d_{x^2-y^2}$-wave), $B_{2g}$ ($d_{xy}$-wave), and $A_{1g}$ ($s_{++}$-wave), as shown in Figs. 5(a)–5(c), respectively. The calculated $|I_c(\vec{r})|$ distributions are markedly different for these three states. In particular, the $B_{1g}$ state exhibits pronounced Josephson nodal lines along the Cu–Cu diagonal directions [Fig. 5(f)], consistent with our experimental observations. In contrast, the $B_{2g}$ state produces a distinct grid-like nodal pattern [Fig. 5(g)], while the $A_{1g}$ state yields an essentially uniform Josephson response without nodal structures [Fig. 5(h)]. These comparisons support a predominantly $d_{x^2-y^2}$-wave pairing in Bi2212. For $Li_{0.84}Fe_{0.16}OHFeSe$, we considered a nodeless $d$-wave pairing [Fig. 5(d)]. Despite the absence of nodes in the superconducting gap on the Fermi surface, the calculated $|I_c(\vec{r})|$ exhibits similar pronounced symmetry-enforced nodal lines [Fig. 5(i)] as in Bi2212, since they both belong to the $B_{1g}$-representation. On the other hand, for the bulk FeSe with $s_{\pm}$-wave pairing belonging to the $A_{1g}$-representation [Fig. 5(e)], no nodal lines/points of $|I_c(\vec{r})|$ are protected, as seen in Fig. 5(j). The $s_{++}$-wave pairing also belongs to the $A_{1g}$-representation and gives similar pattern (not shown). These results are consistent with our experimental observations in relative systems.

Moreover, we note that the experimental Josephson spots around the O sites in Bi2212 exhibit elongated or elliptical shapes rather than circular profiles [Figs. 2(b), 2(f) and 2(g)]. Similar anisotropic features are also observed for the Josephson spots around the midpoints of nearest-neighbor Fe–Fe bonds in $Li_{0.84}Fe_{0.16}OHFeSe$ [Fig. 3(b)]. Such anisotropy is consistent with the local symmetry of these sites, which preserve two mirror symmetries $\sigma_v$ but lacks fourfold rotational symmetry. Consequently, a circular or $C_4$-symmetric Josephson profile is not symmetry-protected. More realistic microscopic calculations that explicitly incorporate the Wannier functions of both Cu and O orbitals or both Fe and Se orbitals and tunneling matrix elements may provide further insight into the origin of these anisotropic features.

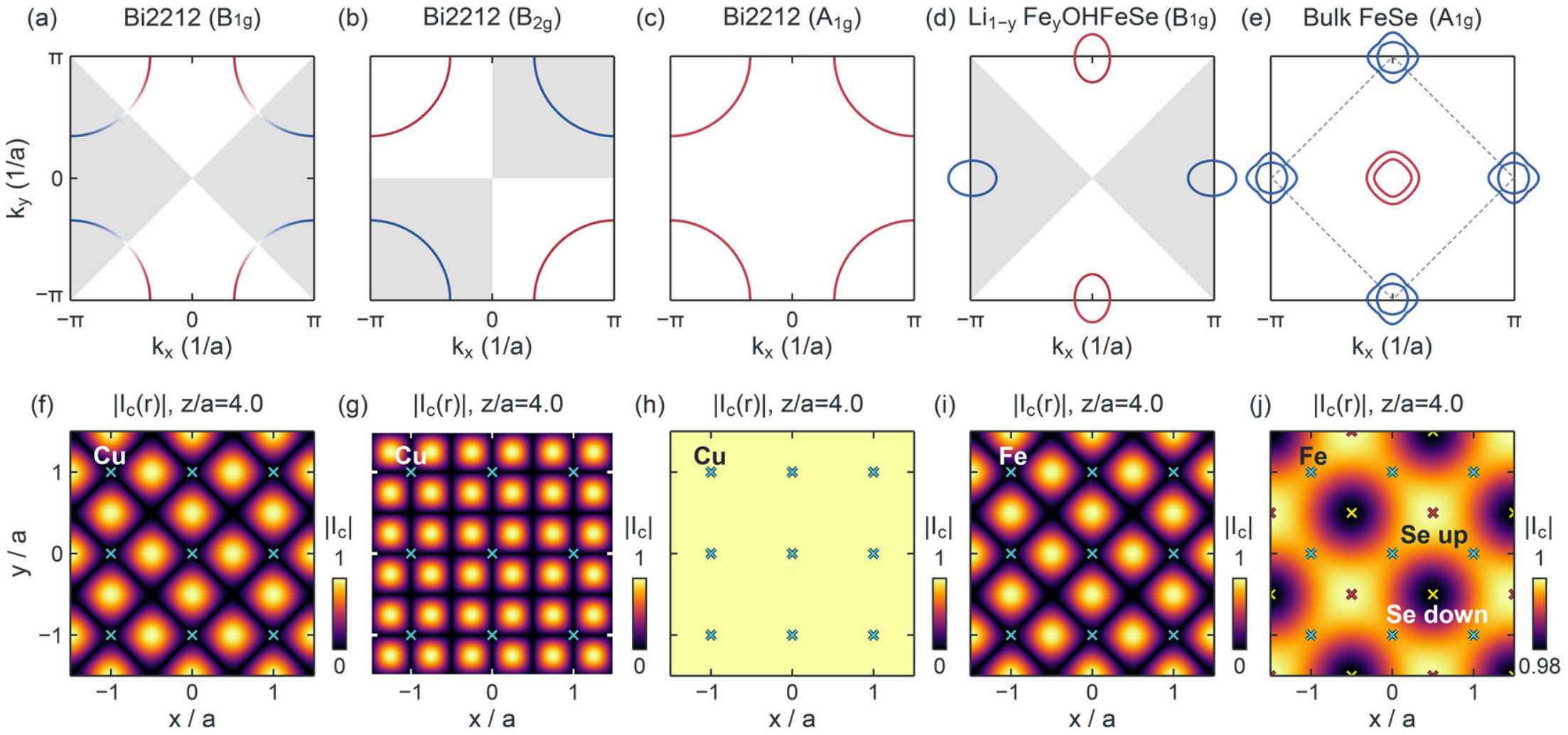

**FIG. 5. Schematic momentum-space gap structures and corresponding real-space Josephson interference patterns for Bi2212, $Li_{0.84}Fe_{0.16}OHFeSe$, and bulk FeSe.** (a-c) Schematic gap structures on the Fermi contours of Bi2212 for $B_{1g}$ ($d_{x^2-y^2}$-wave), $B_{2g}$ ($d_{xy}$-wave), and $A_{1g}$ ($s_{++}$-wave) pairing states, respectively. (d) Nodeless $d$-wave state considered for $Li_{0.84}Fe_{0.16}OHFeSe$. (e) Orbital-selective, sign-changing $s$-wave state ($s_{\pm}$, orbital-selective) considered for bulk FeSe. The dashed lines mark the 2Fe-Brillouin-zone. The red and blue colors represent opposite gap signs. In panels (a), (b), and (d), the white and gray backgrounds mark the sign regions associated with the red and blue contours, respectively. The contour color in panel (a) fades to white at the gap nodes. (f)-(j) Corresponding real-space distributions of the normalized Josephson critical current $|I_c|$ for the candidate pairing states shown in panels (a)-(e), respectively. The cyan, yellow, and red crosses denote the Cu/Fe sites, the lower Se, and the upper Se atoms, respectively. All maps are calculated at a tip height $z/a = 4.0$, where $a$ is the in-plane lattice parameter. The color scale represents the normalized magnitude of $|I_c|$.

## V. CONCLUSION AND PERSPECTIVE

Overall, we have established atomic-scale SJTM technique and demonstrated its capability to probe the spatial structure of Cooper-pair tunneling in unconventional superconductors. A key finding of this work is that the spatial distribution of the Josephson response, particularly the presence and orientation of symmetry-enforced Josephson nodal structures, provides strong constrains on the underlying superconducting order parameter. By combining atomic-resolution Josephson imaging with symmetry analysis and theoretical calculations, we reveal distinct intra-unit-cell Josephson patterns in Bi2212, $Li_{0.84}Fe_{0.16}OHFeSe$, and bulk FeSe. In Bi2212, the pronounced Josephson cancellation provides strong support for predominantly $d_{x^2-y^2}$-wave pairing, placing strong constraints on alternative scenarios involving $s$-wave or mixed $s + d$-wave components [52–55]. In $Li_{0.84}Fe_{0.16}OHFeSe$, the observed symmetry-enforced nodal Josephson structure favors a nodeless $d$-wave pairing scenario over competing sign-preserving or extended $s$-wave states [4,23-32], which belong to the $A_{1g}$ representation and do not generically exhibit robust, symmetry-protected Josephson nodal structures. Further investigation is needed to understand the previous experimental findings that support $A_{1g}$ paring symmetry, such as the behaviors of Yu-Shiba-Rusinov states [27,28] and vortex states [56]. On the other hand, the spatially modulated but finite Josephson response throughout the unit cell in bulk FeSe is incompatible with the $B_{1g}$- and $B_{2g}$-type pairing states considered in our calculations, but is consistent with the pairing states within the $A_{1g}$ representation. However, in the absence of symmetry-protected Josephson nodal structures, identifying a specific pairing state solely from the relative Josephson signal strengths at different atomic sites is challenging, as their quantitative spatial distribution depends sensitively on microscopic details of the theoretical model, including the number of bands involved, gap magnitudes, and momentum-dependent phase structure. Therefore, although our results are consistent with the widely discussed $s_{\pm}$ scenario, they cannot uniquely establish this pairing state, highlighting the need for further phase-sensitive measurements and complementary experimental probes to distinguish among competing $A_{1g}$ pairing states in bulk FeSe.

SJTM combines the phase sensitivity of the Josephson effect with the atomic-scale spatial resolution of STM, providing access to the internal phase structure of superconducting states. Although SJTM measures the magnitude rather than the sign of the local Josephson critical current, the phase information is encoded in its spatial distribution and, particularly in the appearance of symmetry-protected nodal structures. This makes SJTM a powerful complement to conventional quasiparticle spectroscopy, which primarily probes the magnitude and momentum dependence of the superconducting gap but may not uniquely determine its phase structure. More broadly, atomic-scale Josephson imaging opens new opportunities for investigating competing pairing states in unconventional superconductors. Extending this approach to more complex superconducting systems, including multiorbital and spin-triplet superconductors, together with further theoretical developments, may provide new insights into the nature of unconventional superconductivity.

Note added: During the preparation of this manuscript, we became aware of four related works [57–60], reporting similar atomic-scale Josephson interference imaging results, including two studies on iron-based superconductors and two on cuprate superconductors.

# ACKNOWLEDGMENTS

We thank Prof. Kun Jiang and Prof. Zhongxian Zhao for helpful discussions. This work is supported by the National Natural Science Foundation of China (Grants No. 12374140, No. 12494593, No. 12374147, No. 12274205, No. 92365203, No. 12304075), the National Key R&D Program of the MOST of China (Grants No. 2023YFA1406304, No. 2022YFA1403201, No. 2024YFA1408100, No. 2022YFA1403903, No. 2023YFA1406101, No. 2024YFA1611102), the HFNL Self-Deployed Project (No. ZB2602000301), Anhui Provincial Natural Science Foundation (No. 2508085J001).

# DATA AVAILABILITY

The main data supporting the findings of this study are available within the article and its Supplementary Information files. All the raw data generated in this study are available from the corresponding author upon request.